\documentclass[twocolumn,twocolappendix]{aastex702}

\usepackage{array}
\newcolumntype{M}[1]{>{\raggedright\arraybackslash}p{#1}}
\shorttitle{Frequency drifts in FRBs}
\shortauthors{Tong}

\begin{document}

\title{Frequency drift of fast radio bursts: radius-to-frequency mapping in curvature radiation and inverse Compton scattering}

\author{H. Tong}
\affiliation{School of Physics and Materials Science, Guangzhou University, Guangzhou 510006, China; tonghao@gzhu.edu.cn}
\email{tonghao@gzhu.edu.cn}

\begin{abstract}
Frequency drifts of fast radio bursts can be read as a radius-to-frequency mapping. For curvature radiation with a constant Lorentz factor the drift is purely geometric: $\nu\propto r^{-1}$ at a fixed line of sight and $\nu\propto r^{-1/2}$ along a field line, so that $\dot\nu\propto\nu^{\beta}$ with $\beta=2$ and 3. For coherent inverse Compton scattering the drift instead measures the radial profile of the Lorentz factor $\gamma\propto[1+(r/R_{\rm scale})^{s}]^{-1}$. We derive $\beta$ in closed form for two viewing geometries: a fixed line of sight is too shallow, whereas a single field line reproduces the observed $\beta\simeq2$--$2.5$ for $7/6\lesssim s\lesssim3/2$ and predicts a brief upward drift near the turning point. If the seed frequency decays as $\nu_0\propto[1+(t/t_{\rm scale})^{p}]^{-1}$, the exponent depends only on $2s+p$ (fixed line of sight) or $2s-1+p$ (along a field line), and a constant $\gamma$ with $p=1$ or 3 again gives $\beta=2$; the exponent alone then cannot separate a cooling bunch from a damping seed.
\end{abstract}


\section{Introduction}

Fast radio bursts (FRBs) are millisecond radio transients with extremely high brightness temperatures, which require coherent emission \citep{lorimer07}; see \citet{zhang23review} for a review. The discovery of repeating sources showed that at least some FRBs are non-catastrophic \citep{chime19}, and the Galactic magnetar SGR 1935+2154, with its FRB-like burst FRB 200428, strengthened the link between FRBs and magnetars \citep{bochenek20,chime20,li20sgr}. Magnetospheric models are attractive because pulsar emission geometry can be transferred to FRBs with few modifications.

A key clue is the downward frequency drift of sub-bursts, the ``sad trombone'' effect \citep{hessels19,josephy19}, which is common in repeaters but uncommon in apparent one-offs \citep{pleunis21}. Measurements of the drift-rate--frequency relation in the host-galaxy frame give $\dot\nu\propto\nu^{\beta}$ with $\beta\simeq2$--$2.5$: $2.45\pm0.19$ from a repeater sample \citep{wang22}, $2.48$ \citep{zhou22}, $2.18\pm0.07$ \citep{chamma23}, and $2.0\pm0.2$ from sub-burst slopes across nine sources \citep{brown24}. Large FAST samples of FRB 20240114A show that upward drifting exists but is rare, with a down-to-up ratio of about $9.4:1$ \citep{zhang26b,zhang26a}.

Magnetospheric radius-to-frequency mapping (RFM), in which higher frequencies come from lower altitudes, naturally produces downward drifting in curvature radiation \citep{ruderman75,cordes78,wang19,lyutikov20}; propagation effects such as plasma lensing can produce drifts of either sign \citep{tuntsov21,liphysics26}, as can decelerating synchrotron-maser shocks \citep{metzger19,margalit20,rajabi20}. Coherent inverse Compton scattering (ICS) was proposed for FRBs by \citet{zhang22} and developed by \citet{qu22} and \citet{qu23,quzhang24}, building on the pulsar ICS model \citep{qiao98,xu00,qiao01}; the drift has been attributed there to a decreasing Lorentz factor or a damping seed wave \citep{zhang22}, or to the Lorentz factor of an accelerating outflow \citep{beloborodov26,nishiura26}.

Here we reproduce the curvature-radiation RFM of \citet{tong22} (hereafter Paper I) as a baseline, then derive the corresponding ICS predictions for two viewing geometries and a family of Lorentz-factor profiles, and compare them with the measurements. We finally allow the seed frequency to decay with time and ask whether the exponent can discriminate between a declining Lorentz factor and a damping seed wave.

\section{Curvature radiation: a baseline}

\begin{figure}
\epsscale{1.0}
\plotone{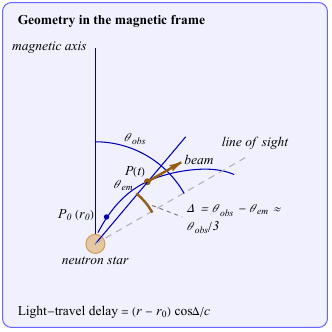}
\caption{Schematic geometry of the rotating magnetosphere.}
\label{fig:geom}
\end{figure}

We follow Section~2 of Paper I; the geometry is sketched in Figure~\ref{fig:geom}. The derivation relates observer time, radius and frequency in turn; only the frequency--radius relation is the RFM, which depends on the emission mechanism, the other two being geometrical. Let $\theta_{\rm em}$ be the magnetic colatitude of the emission point, $\theta_{\rm obs}$ that of the line of sight, and $\Delta\equiv\theta_{\rm obs}-\theta_{\rm em}$. An event emitted at coordinate time $t$ and radius $r$ arrives at $T=t+[D-r\cos\Delta]/c$, so that the observer time measured from the beginning of the burst ($t=0$, $r=r_0$) is
\begin{equation}
t_{\rm obs}=t-\frac{r\cos\Delta-r_0\cos\Delta_0}{c}.
\label{eq:arrival}
\end{equation}
For a dipole field line, beam alignment requires the line of sight to be tangent to the field, which fixes the emission colatitude at two thirds of the viewing colatitude, $\theta_{\rm em}=2\theta_{\rm obs}/3$, and makes the separation one third of it, $\Delta=\theta_{\rm obs}/3$. A burst much shorter than the rotation period has a frozen $\Delta$ and a nearly radial displacement, so that equation~(\ref{eq:arrival}) becomes
\begin{equation}
t_{\rm obs}\simeq t\left[1-\cos\left(\theta_{\rm obs}/3\right)\right]\equiv\frac{t}{f},
\qquad
f\simeq\frac{18}{\theta_{\rm obs}^{2}},
\label{eq:f}
\end{equation}
with $f=18.17$ for $\theta_{\rm obs}=1$~rad.

The emission radius follows from the motion of the bunch along the field line. On a fixed field line $r=r_e\sin^2\theta_{\rm em}$ with $r_e$ constant, so the radius at coordinate time $t$ is
\begin{equation}
r(t)=r_0\,\frac{\sin^2\theta_{\rm em}(t)}{\sin^2\theta_{\rm em}(0)}
\simeq r_0+\Delta s(t)=r_0+ct,
\label{eq:rt}
\end{equation}
where the near-radial approximation holds to order $\theta_{\rm em}^2/8$ (equation~6 of Paper I). Eliminating $t$ between equations~(\ref{eq:f}) and~(\ref{eq:rt}) gives
\begin{equation}
r(t_{\rm obs})=r_0+fct_{\rm obs}.
\label{eq:rA}
\end{equation}

\begin{figure}
\epsscale{0.95}
\plotone{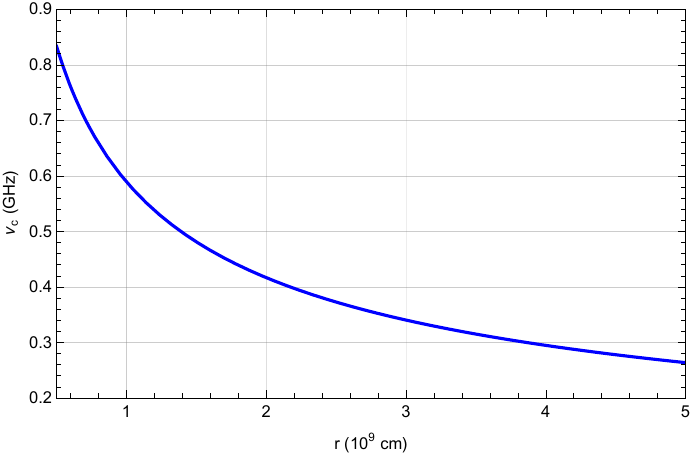}
\epsscale{0.95}
\plotone{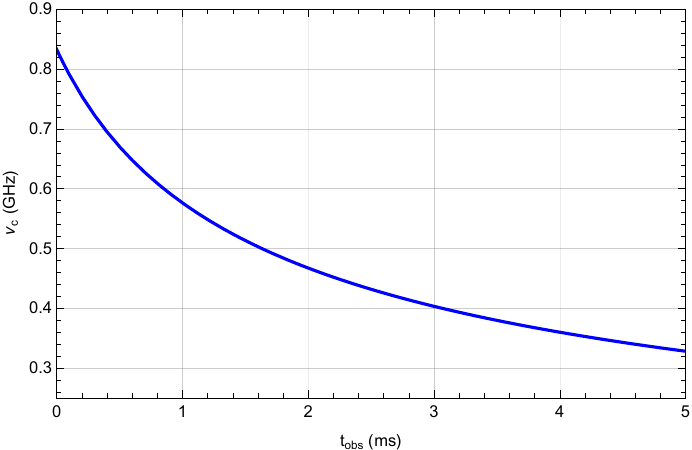}
\caption{Curvature radiation with a single field line, computed from equation~(\ref{eq:rfmnu}) with $\alpha=1/2$ and equation~(\ref{eq:nutobs}), with $\gamma\simeq630$, $r_e=5\times10^9$~cm, $r_0=5\times10^8$~cm, and $\theta_{\rm obs}=1$~rad. (a) Frequency versus emission radius. (b) Frequency versus observer time, using equation~(\ref{eq:rA}); see Appendix~\ref{app:selfcons} for the self-consistent case.}
\label{fig:CR}
\end{figure}

The last step is the RFM. Curvature radiation is emitted at the local curvature radius,
\begin{equation}
\nu_c=\frac{3c\gamma^{3}}{4\pi\rho},
\label{eq:nuC}
\end{equation}
and the Lorentz factor is taken to be constant, as in previous RFM calculations, so that the mapping is purely geometric: the frequency varies with radius only because $\rho$ does. For a dipole at small colatitude the curvature radius is
\begin{equation}
\rho\simeq
\left\{
\begin{array}{@{}ll@{}}
2r/\theta_{\rm obs}, & \mbox{fixed line of sight},\\[4pt]
\frac{4}{3}\,(r_e r)^{1/2}, & \mbox{along a field line},
\end{array}
\right.
\label{eq:rho}
\end{equation}
where $r_e$ is the apex radius of the field line through the emission point. The two rows differ in what is held fixed. At a fixed line of sight each radius is sampled on a different field line, with $r_e=r/\sin^2\theta_{\rm em}\simeq9r/(4\theta_{\rm obs}^2)$ for $\theta_{\rm em}=2\theta_{\rm obs}/3$, so that $r_e\propto r$ and $\rho$ grows linearly with radius. Along a field line $r_e$ is constant and the colatitude grows with radius, so that $\rho\propto r^{1/2}$. Substituting equation~(\ref{eq:rho}) into equation~(\ref{eq:nuC}) gives the RFM,
\begin{equation}
\begin{array}{@{}l@{}}
\nu_c(r)=\nu_0\left(\displaystyle\frac{r}{r_0}\right)^{-\alpha},\quad
\nu_0=\displaystyle\frac{3c\gamma^{3}}{4\pi\rho_0},\\[7pt]
\alpha=
\left\{
\begin{array}{@{}ll@{}}
1, & \mbox{fixed line of sight},\\
1/2, & \mbox{along a field line},
\end{array}
\right.
\end{array}
\label{eq:rfmnu}
\end{equation}
with $\rho_0=\rho(r_0)$ from equation~(\ref{eq:rho}); the two cases therefore differ in $\nu_0$ as well as in $\alpha$. Combining equations~(\ref{eq:rA}) and~(\ref{eq:rfmnu}) then gives the frequency as a function of observer time,
\begin{equation}
\nu_c(t_{\rm obs})=\nu_0\left(1+\frac{fct_{\rm obs}}{r_0}\right)^{-\alpha},
\label{eq:nutobs}
\end{equation}
which is the curve plotted in Figure~\ref{fig:CR}. We use the radius--observer-time relation of equation~(\ref{eq:rA}) for both geometries; the self-consistent field-line case is treated in Appendix~\ref{app:selfcons}.

Differentiating equation~(\ref{eq:nutobs}),
\begin{equation}
\frac{\dot\nu}{\nu}=-\frac{\alpha fc}{r_0+fct_{\rm obs}}=-\frac{\alpha fc}{r},
\qquad
\tau\equiv\frac{\nu}{|\dot\nu|}=\frac{r}{\alpha fc},
\label{eq:drift}
\end{equation}
so that the drift rate is a power law of the frequency,
\begin{equation}
\dot\nu\propto\nu^{\beta},
\qquad
\beta\equiv\frac{d\ln|\dot\nu|}{d\ln\nu}=1+\frac1\alpha .
\label{eq:beta}
\end{equation}
Here and below $\beta$ denotes this drifting-rate exponent, not the particle speed of Section~\ref{sec:ics}. The two geometries therefore give $\beta=2$ at a fixed line of sight and $\beta=3$ along a field line, with $\tau\simeq0.9$ and $1.8$~ms at $t_{\rm obs}=0$ for $r_0=5\times10^8$~cm and $\theta_{\rm obs}=1$~rad. For $r_e=5\times10^9$~cm the curve of Figure~\ref{fig:CR} is normalized to $\nu_0=0.83$~GHz at $r_0$, which corresponds to $\gamma\simeq630$, and falls to $0.26$~GHz at $5\times10^9$~cm.

RFM is specified by two dimensionless indices: $\alpha$, the exponent in the frequency--radius relation $\nu\propto r^{-\alpha}$ (equation~\ref{eq:rfmnu}), and $\beta$, the exponent in the drift-rate--frequency relation $\dot\nu\propto\nu^{\beta}$ (equation~\ref{eq:beta}). Different emission mechanisms and geometries give different pairs of $\alpha$ and $\beta$, and these are the quantities that can be confronted with observations directly. For FRBs it is $\beta$ that is measured from the drifting sub-bursts, so the comparison with data below is made chiefly through $\beta$.

The drift rate of an individual burst can be measured \citep{hessels19,chamma23,zhang26a} and, via $\tau=\nu/|\dot\nu|$, converted into a time scale that equation~(\ref{eq:drift}) identifies with the emission radius. A typical $\tau\sim1$~ms then gives $r\sim5\times10^{8}$~cm, the emission height adopted below.

\section{Coherent inverse Compton scattering}
\label{sec:ics}

For a relativistic bunch the ICS frequency is
\begin{equation}
\nu_{\rm ICS}\simeq\gamma^{2}\nu_0\left(1-\frac{v}{c}\cos\theta_i\right)\simeq\gamma^{2}\nu_0\,\frac{\theta_i^{2}}{2},
\label{eq:icsfreq}
\end{equation}
where $\nu_0$ is the seed-wave frequency, $v$ the particle speed, and $\theta_i$ the angle between the seed photons and the particle velocity \citep{qiao98,xu00,zhang22,quzhang24}; the second form holds for $1/\gamma\ll\theta_i\ll1$. It shows that, for a fixed seed frequency, the frequency depends on the Lorentz factor and the incident angle, with $\nu_0$ setting only the normalization: all of the radial dependence, and hence the drift, then comes from $\gamma$ and $\theta_i$. Sections~\ref{sec:icssight} and~\ref{sec:icsfield} below take $\nu_0$ to be constant; a time-dependent seed is treated in Section~\ref{sec:seed}. If the seed photons travel radially, $\theta_i$ is the angle between the field line and the radial direction, which is half the colatitude of the emission point (as in the pulsar ICS treatment of \citet{tong25}), so that
\begin{equation}
\theta_i\simeq\frac{\theta_{\rm em}}{2}=
\left\{
\begin{array}{@{}ll@{}}
\theta_{\rm obs}/3, & \mbox{fixed line of sight},\\[3pt]
\frac{1}{2}\left(r/r_e\right)^{1/2}, & \mbox{along a field line,}
\end{array}
\right.
\label{eq:thetai}
\end{equation}
the second row following from $r=r_e\sin^2\theta_{\rm em}$. In Sections~\ref{sec:icssight} and~\ref{sec:icsfield} the seed frequency is constant and the Lorentz factor decreases outward as
\begin{equation}
\gamma(r)=\frac{\gamma_0}{1+\left(r/R_{\rm scale}\right)^{s}}
\equiv\frac{\gamma_0}{1+y},
\qquad
y\equiv\left(\frac{r}{R_{\rm scale}}\right)^{s},
\label{eq:gammaS}
\end{equation}
which is a power-law decline of index $s$ at large radius. The index $s$ controls the drift rate and is kept free; $s=1$ corresponds to cooling at a rate proportional to $\gamma^{2}$ in an approximately constant field, and $s=2$ to the illustration below. We adopt $R_{\rm scale}\sim10^{9}$~cm as fiducial, comparable to the half-decay radius $R_e/(2\xi_1)$ of the linear profile below for a slow magnetar with $P\sim1$--$3$~s.

The illustrations use $\gamma_0=500$ and $\nu_0=10^{5}$~Hz ($4\times10^{5}$~Hz along a field line); the higher seed frequency compensates the small incident angle of the radial-seed geometry. The exponents and time scales are unaffected.

\begin{figure}
\epsscale{1.05}
\plotone{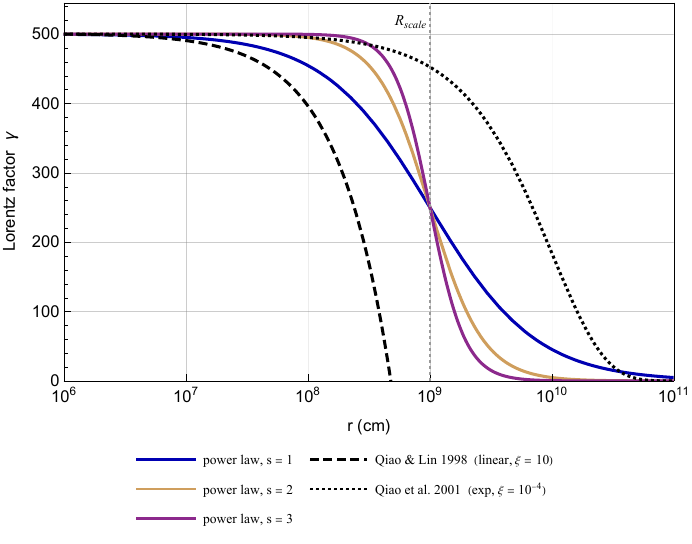}
\caption{Lorentz-factor profiles. Solid: equation~(\ref{eq:gammaS}) with $s=1$, 2, and 3 in order of increasing steepness, $\gamma_0=500$, and $R_{\rm scale}=10^{9}$~cm (vertical dashed line). Black dashed: the linear law of equation~(\ref{eq:qiao}) with $\xi_1=10$ and $R_e=4.8\times10^{9}$~cm, which vanishes at $r\simeq4.8\times10^{8}$~cm. Black dotted: the exponential law of equation~(\ref{eq:qiao}) with decay length $R/\xi_2=10^{10}$~cm.}
\label{fig:profiles}
\end{figure}

This family differs from the empirical laws of \citet{qiao98} and \citet{qiao01},
\begin{equation}
\gamma=\gamma_0\left[1-\xi_1\frac{r-R}{R_e}\right],
\qquad
\gamma=\gamma_0\exp\left[-\xi_2\frac{r-R}{R}\right],
\label{eq:qiao}
\end{equation}
where $R_e=\lambda Pc/2\pi$ ($\lambda\ge1$) is the field-line apex radius (the $r_e$ of equation~\ref{eq:rho}) and $R$ the stellar radius; $\xi_1$ and $\xi_2$ scale the linear and exponential decays, respectively \citep{qiao01}. Both are shown in Figure~\ref{fig:profiles} for $\xi_1=10$, $R_e\simeq4.8\times10^{9}$~cm and $R/\xi_2=10^{10}$~cm. Neither has a power-law tail, and at a fixed line of sight they give exponents of $1/2$ and $1$, below our family. By contrast, \citet{beloborodov26} and \citet{nishiura26} assign an increasing $\gamma$ to an accelerating outflow.

\subsection{Case A: fixed line of sight}
\label{sec:icssight}

\begin{figure}
\epsscale{0.9}
\plotone{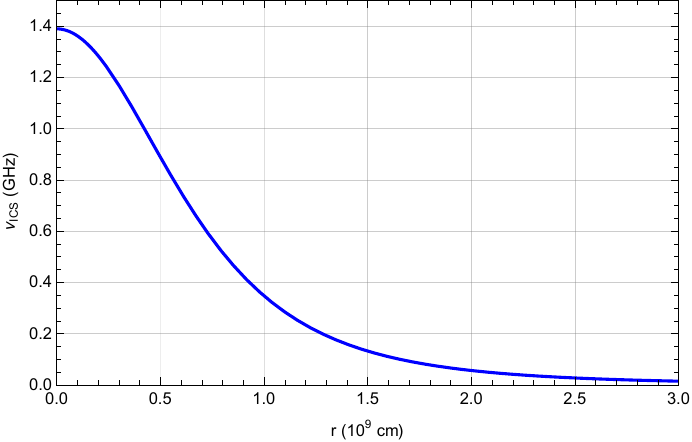}
\epsscale{0.9}
\plotone{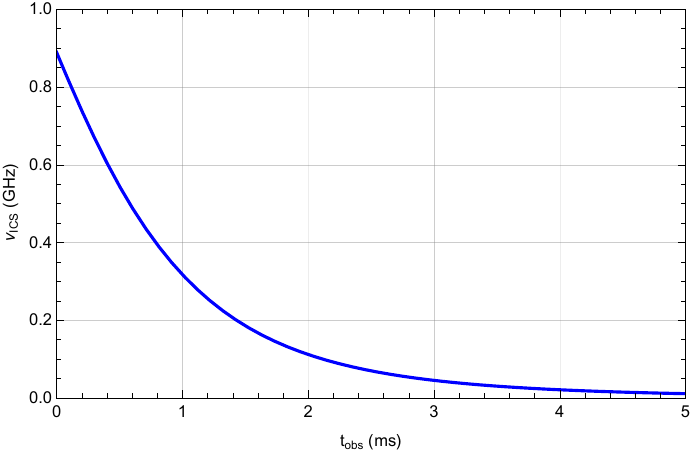}
\caption{ICS frequency for a fixed line of sight, computed from equation~(\ref{eq:nuA}) and the radius--time relation of equation~(\ref{eq:rA}), with $s=2$, $\gamma_0=500$, $\nu_0=10^{5}$~Hz, $\theta_{\rm obs}=1$~rad, $R_{\rm scale}=10^{9}$~cm, and $r_0=5\times10^{8}$~cm. (a) Frequency versus emission radius. (b) Frequency versus observer time; $\tau_A\simeq1.15$~ms at $r_0$.}
\label{fig:A}
\end{figure}

The incident angle is then fixed at one third of the viewing colatitude, equation~(\ref{eq:thetai}), so that equations~(\ref{eq:icsfreq})--(\ref{eq:thetai}) give
\begin{equation}
\nu^{(A)}(r)=\frac{\theta_{\rm obs}^{2}}{18}\,\gamma_0^{2}\nu_0\,(1+y)^{-2},
\label{eq:nuA}
\end{equation}
a pure Lorentz-factor mapping. The local frequency--radius slope is
\begin{equation}
\alpha_{\rm eff}^{(A)}\equiv-\frac{d\ln\nu}{d\ln r}=\frac{2sy}{1+y},
\label{eq:alphaA}
\end{equation}
which tends to $2s$. The exponent relevant to the observed drift-rate relation is not simply one plus the inverse of this slope, because the slope itself varies with radius. With $\dot\nu/\nu=-\alpha_{\rm eff}fc/r$ in place of equation~(\ref{eq:drift}), the definition of equation~(\ref{eq:beta}) gives
\begin{equation}
\beta_{\rm eff}=1+\frac{1}{\alpha_{\rm eff}}-\frac{1}{\alpha_{\rm eff}}\frac{d\ln\alpha_{\rm eff}}{d\ln r},
\label{eq:betagen}
\end{equation}
and substituting equation~(\ref{eq:alphaA}),
\begin{equation}
\beta_{\rm eff}^{(A)}=1+\frac{1}{2s}-\frac{s-1}{2sy}
\longrightarrow\frac{2s+1}{2s}.
\label{eq:betA}
\end{equation}
The frequency decreases monotonically, and for $s>1$ the exponent rises toward its limit from below (it is constant for $s=1$). For $s=2$ it approaches $5/4$ from below (Figure~\ref{fig:betagen}a). Figure~\ref{fig:A} shows illustrative curves for $\gamma_0=500$ and $\nu_0=10^{5}$~Hz; the drift time scale at $r_0$ is $\tau_A\simeq1.15$~ms.

\subsection{Case B: motion along a single field line}
\label{sec:icsfield}

Relativistic beaming restricts the observable emission to where the field line is tangent to the line of sight, which for a dipole fixes $\theta_{\rm em}=2\theta_{\rm obs}/3$ (Section~2). The two geometries considered here are limiting idealizations that satisfy this condition in different ways. At a fixed line of sight the tangency holds at every radius, but on a different field line (Section~\ref{sec:icssight}): a static observer thus samples a sequence of field lines. Along a single field line the tangent rotates as the bunch moves outward, so a run of radii is visible only if the line of sight sweeps across it; in a rotating magnetosphere both $\theta_{\rm obs}$ and the emission height increase with phase \citep{qiao01,tong25}, as in case B. We keep both geometries.

\begin{figure}
\epsscale{0.9}
\plotone{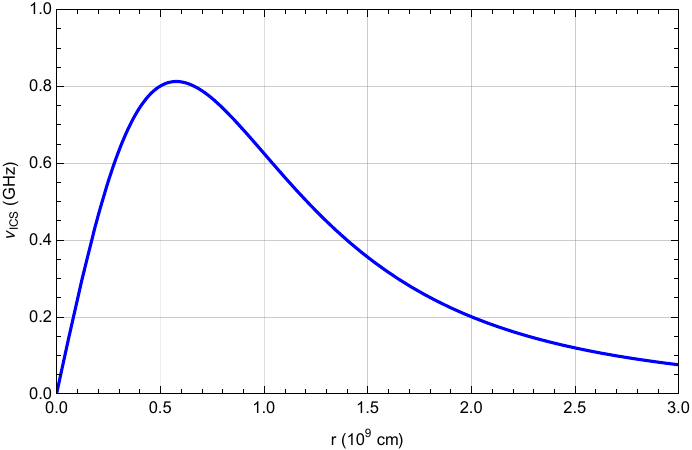}
\epsscale{0.9}
\plotone{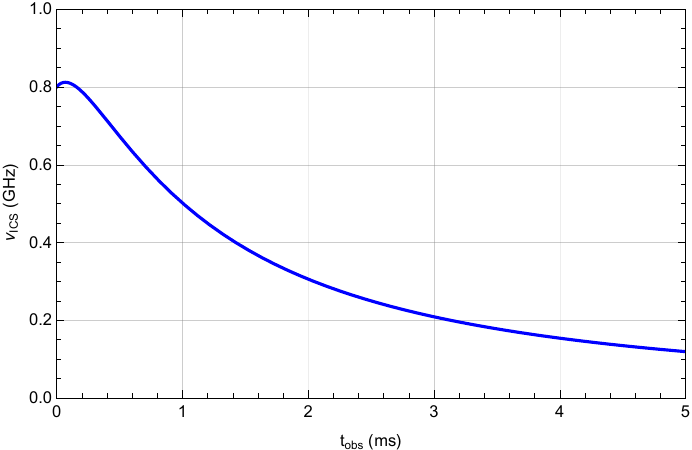}
\caption{ICS frequency along a single dipole field line, computed from equations~(\ref{eq:nuB}) and~(\ref{eq:rB}), with $s=2$, $\gamma_0=500$, $\nu_0=4\times10^{5}$~Hz, $r_e=5\times10^{9}$~cm, $R_{\rm scale}=10^{9}$~cm, and $r_0=5\times10^{8}$~cm. (a) Frequency versus emission radius; the peak is the turning point. (b) Frequency versus observer time; the drift turns downward after a brief upward segment.}
\label{fig:B}
\end{figure}

Along a dipole field line the incident angle grows with radius, equation~(\ref{eq:thetai}), and equation~(\ref{eq:icsfreq}) gives
\begin{equation}
\nu^{(B)}(r)\simeq\frac{\gamma_0^{2}\nu_0}{8r_e}\,r\,(1+y)^{-2},
\label{eq:nuB}
\end{equation}
the extra factor $r$ coming from the growth of the incident angle. The arrival time is now dominated by this growth rather than by the radial displacement, since $\cos\Delta\simeq1-r/(8r_e)$, and equation~(\ref{eq:arrival}) gives
\begin{equation}
r(t_{\rm obs})=\sqrt{r_0^{2}+8r_ec\,t_{\rm obs}}.
\label{eq:rB}
\end{equation}
Differentiating equations~(\ref{eq:nuB}) and~(\ref{eq:rB}),
\begin{equation}
\frac{\dot\nu}{\nu}=\frac{4r_ec\left[1-(2s-1)y\right]}{r^{2}(1+y)},
\label{eq:dnuB}
\end{equation}
which changes sign at a radius set by $R_{\rm scale}$ and $s$, provided $s>1/2$; below it the drift is upward and above it downward. The corresponding exponent, from equation~(\ref{eq:betagen}), is
\begin{equation}
\beta_{\rm eff}^{(B)}=\frac{(4s^{2}-1)y^{2}-(2s^{2}+2)y-1}{\left[1-(2s-1)y\right]^{2}}
\longrightarrow\frac{2s+1}{2s-1}.
\label{eq:betB}
\end{equation}
At small radius the growing incident angle dominates and the frequency drifts upward; at large radius the decline of $\gamma$ dominates and the drift is downward. The upward segment is brief for the profile shown, and shallower profiles make it longer and more prominent (Figure~\ref{fig:B}).

For constant $\gamma$ ($s=0$), the case implicitly adopted for curvature radiation, a fixed line of sight gives no mapping and no drift, while along a field line the frequency grows linearly with radius with $\beta=-1$ (equation~\ref{eq:betB}) and no turning point. For a constant seed, downward drift therefore requires $s>0$ at a fixed line of sight and $s>1/2$ along a field line, below which the growth of the incident angle dominates.

\subsection{Time-dependent seed frequency}
\label{sec:seed}

\citet{zhang22} noted that a damping seed wave can also produce a downward drift. We allow the seed frequency to evolve with coordinate time as\footnote{An exponentially damped seed \citep{zhang22,quzhang24,qu26,xiao26}, $\nu_0\propto e^{-t/t_{\rm scale}}$, gives $\beta\to1$ in both geometries, well below the measured $\beta\simeq2$--$2.5$; power-law damping is therefore adopted.}
\begin{equation}
\nu_0(t)=\frac{\nu_0}{1+(t/t_{\rm scale})^p},\qquad
w\equiv\left(\frac{t}{t_{\rm scale}}\right)^p ,
\label{eq:seedlaw}
\end{equation}
where $\nu_0=\nu_0(0)$ is the initial seed frequency, equal to the constant seed of the preceding sections, and $t_{\rm scale}$ and $p\ge0$ are free. The origin of the coordinate time is arbitrary, so we write $t=r/c$, for which $w=(r/ct_{\rm scale})^p$: the offset $r_0/c$ of equation~(\ref{eq:rt}) is absorbed into $t_{\rm scale}$, and only the index $p$ affects the exponent below.\footnote{With $t\simeq r/c$, the Lorentz-factor profile of equation~(\ref{eq:gammaS}) can also be read as a decline in coordinate time, $\gamma=\gamma_0[1+(t/t_\gamma)^s]^{-1}$ with $t_\gamma=R_{\rm scale}/c$. In observer time the mapping is linear at a fixed line of sight (equation~\ref{eq:rA}) but quadratic along a field line (equation~\ref{eq:rB}), where the effective index is $s/2$. For this reason equation~(\ref{eq:nuseed}) contains the two factors $(1+y)^{-2}$ and $(1+w)^{-1}$ on an equal footing: a decline of $\gamma$ with radius and a decay of the seed with time enter the slope in exactly the same way, as shown by equation~(\ref{eq:alphaseed}).} The parameter $p=0$ recovers the constant seed of the preceding subsections; $p=1$, 2, and 3 correspond to progressively faster damping.

We first hold the Lorentz factor fixed, $s=0$, so that only the seed evolves. The factor $(1+y)^{-2}$ in equations~(\ref{eq:nuA}) and~(\ref{eq:nuB}) is then constant and is absorbed into the normalization of $\gamma_0$; since $\nu\propto\nu_0(t)$, the seed enters both geometries through $(1+w)^{-1}$,
\begin{equation}
\begin{array}{@{}l@{}}
\nu^{(A)}(r)=\displaystyle\frac{\theta_{\rm obs}^{2}}{18}\,\gamma_0^{2}\nu_0\,(1+w)^{-1},\\[6pt]
\nu^{(B)}(r)=\displaystyle\frac{\gamma_0^{2}\nu_0}{8r_e}\,r\,(1+w)^{-1},
\end{array}
\label{eq:nuseedzero}
\end{equation}
and the local slope is $\alpha_{\rm eff}^{(A)}=pw/(1+w)$, with $\alpha_{\rm eff}^{(B)}=\alpha_{\rm eff}^{(A)}-1$. Substituting into equation~(\ref{eq:betagen}) gives
\begin{equation}
\begin{array}{@{}ll@{}}
\displaystyle\beta_{\rm eff}^{(A)}=1+\frac{1}{p}-\frac{p-1}{pw},&\\[7pt]
\displaystyle\beta_{\rm eff}^{(B)}=1+\frac{2(1+w)}{(p-1)w-1}-\frac{p^{2}w}{[(p-1)w-1]^{2}} .
\end{array}
\label{eq:betaseedzero}
\end{equation}
For $p=1$ the first expression is exactly $2$ at every radius, the value that curvature radiation gives at a fixed line of sight. For $p=1$, 2, and 3 the fixed-sight exponent tends to $2$, $3/2$, and $4/3$, so the measured range $2$--$2.5$ requires $2/3\lesssim p\lesssim1$. Along a single field line $p=1$ gives $\alpha_{\rm eff}^{(B)}<0$ everywhere and hence no downward drift; $p=2$ and $3$ give exponents of $3$ and $2$, requiring $7/3\lesssim p\lesssim3$. Notably, $p=1$ at a fixed line of sight and $p=3$ along a field line both give $\beta_{\rm eff}=2$.

\begin{figure}
\epsscale{0.9}
\plotone{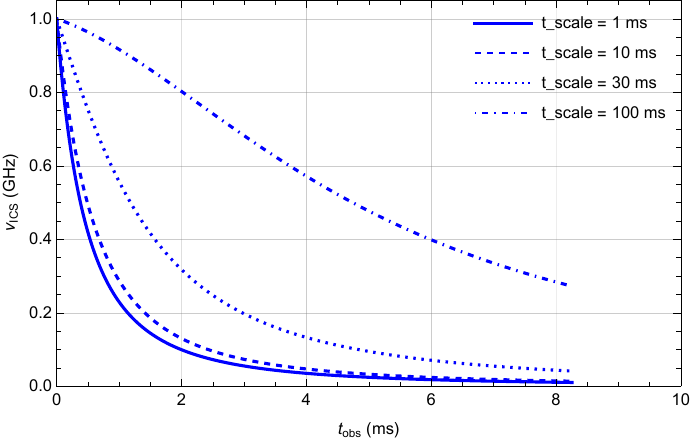}
\epsscale{0.9}
\plotone{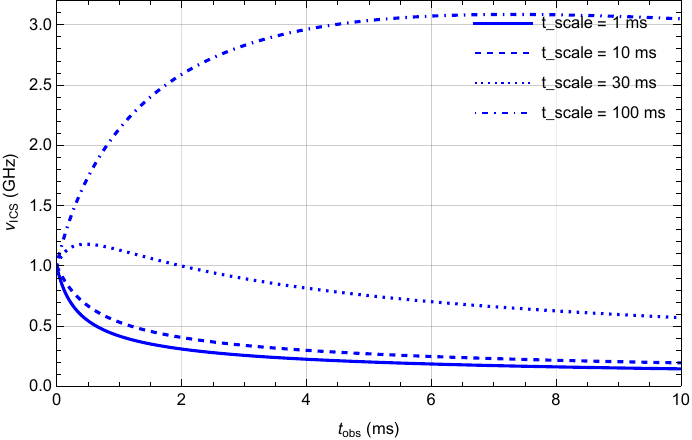}
\caption{Frequency tracks for $s=0$ and $p=2$, computed from equations~(\ref{eq:nuseedzero}), (\ref{eq:rA}) and~(\ref{eq:rB}) for several values of $t_{\rm scale}$. (a) Fixed line of sight: the break in the track moves to later times as $t_{\rm scale}$ increases, while the exponent remains at $\beta_{\rm eff}=3/2$. (b) Single field line: the frequency first rises to a maximum on the scale of $ct_{\rm scale}$ and then falls; the peak moves to later times as $t_{\rm scale}$ increases.}
\label{fig:tstrack}
\end{figure}

Figure~\ref{fig:tstrack} shows the tracks for several $t_{\rm scale}$. (a) At a fixed line of sight the track changes slope when the seed break passes, but the exponent stays at its plateau value. (b) Along a field line the frequency first rises to a maximum and then falls; the peak moves into the burst as $t_{\rm scale}$ increases, and for short $t_{\rm scale}$ lies outside it, leaving a monotonic drift.

We now allow the Lorentz factor to decline with radius as well, $\gamma(r)=\gamma_0/(1+y)$, while the seed continues to decay. Both effects enter the frequency through
\begin{equation}
\begin{array}{@{}l@{}}
\nu^{(A)}(r)=\displaystyle\frac{\theta_{\rm obs}^{2}}{18}\,\gamma_0^{2}\nu_0\,(1+y)^{-2}(1+w)^{-1},\\[6pt]
\nu^{(B)}(r)=\displaystyle\frac{\gamma_0^{2}\nu_0}{8r_e}\,r\,(1+y)^{-2}(1+w)^{-1},
\end{array}
\label{eq:nuseed}
\end{equation}
where $y$ is defined in equation~(\ref{eq:gammaS}). Because logarithmic derivatives add, the local frequency--radius slope acquires a second term,
\begin{equation}
\alpha_{\rm eff}^{(A)}=\frac{2sy}{1+y}+\frac{pw}{1+w},
\qquad
\alpha_{\rm eff}^{(B)}=\alpha_{\rm eff}^{(A)}-1 .
\label{eq:alphaseed}
\end{equation}
The seed decay thus contributes to the drift in exactly the same way as a decline of $\gamma$ does. Substituting equation~(\ref{eq:alphaseed}) in equation~(\ref{eq:betagen}), the exponent is
\begin{equation}
\begin{array}{@{}l@{}}
\displaystyle\beta_{\rm eff}^{(A)}=1+\frac{1}{\alpha_{\rm eff}^{(A)}}
-\frac{1}{(\alpha_{\rm eff}^{(A)})^2}\left[\frac{2s^{2}y}{(1+y)^{2}}+\frac{p^{2}w}{(1+w)^{2}}\right],\\[8pt]
\displaystyle\beta_{\rm eff}^{(B)}=1+\frac{2}{\alpha_{\rm eff}^{(B)}}
-\frac{1}{(\alpha_{\rm eff}^{(B)})^2}\left[\frac{2s^{2}y}{(1+y)^{2}}+\frac{p^{2}w}{(1+w)^{2}}\right],
\end{array}
\label{eq:betaseed}
\end{equation}
which reduces to equations~(\ref{eq:betaseedzero}) when $s=0$ and to equations~(\ref{eq:betA}) and~(\ref{eq:betB}) when $p=0$. For $y,w\gg1$ both slopes saturate and
\begin{equation}
\beta_{\rm eff}^{(A)}\longrightarrow1+\frac{1}{2s+p},
\qquad
\beta_{\rm eff}^{(B)}\longrightarrow1+\frac{2}{2s-1+p}.
\label{eq:betaseedlim}
\end{equation}
The two effects are degenerate: only the combination $2s+p$ (fixed line of sight) or $2s-1+p$ (single field line) can be measured from the asymptotic exponent. Thus $(s,p)=(1,0)$, $(1/2,1)$ and $(0,2)$ all give $\beta_{\rm eff}^{(A)}\to3/2$. Adding a seed decay to a given $\gamma$ profile shifts the plateau by only $1/(2s)-1/(2s+p)$, which is $0.083$ for $s=2$ and $p=2$, smaller than the uncertainties of the measured exponents quoted in Section~1. The time scale $t_{\rm scale}$ does not appear in equations~(\ref{eq:betaseedlim}) at all; it only fixes where the break falls in the frequency--time plane (Figure~\ref{fig:tstrack}a). The two mechanisms therefore cannot be separated by the drift-rate exponent alone.

\section{Comparison with observations and previous work}

Panels~(a) of Figures~\ref{fig:CR}, \ref{fig:A}, and \ref{fig:B} show the RFM, as in pulsar studies \citep{ruderman75,cordes78}; in Figure~\ref{fig:B}a the rising branch is the inner cone and the falling branch the outer cone of the pulsar ICS model \citep{qiao98,qiao01}. For FRBs only the observer-time dependence is measured (panels b of Figures~\ref{fig:CR}, \ref{fig:A}, \ref{fig:B}, and~\ref{fig:tstrack}); a single burst is compared through its drift rate (equation~\ref{eq:drift}), a population through the exponent $\beta$ in $\dot\nu\propto\nu^{\beta}$.

\subsection{The drift-rate exponent}
\label{sec:betaobs}

The measured exponent is $\beta_{\rm obs}\simeq2$--$2.5$ \citep{wang22,zhou22,chamma23,brown24}. Curvature radiation gives $\beta=2$ at a fixed line of sight and $3$ along a field line, independent of radius; the former matches the data, the latter is slightly steep. The self-consistent field-line value is $\beta=5$ (Appendix~\ref{app:selfcons}).

\begin{figure}
\epsscale{0.9}
\plotone{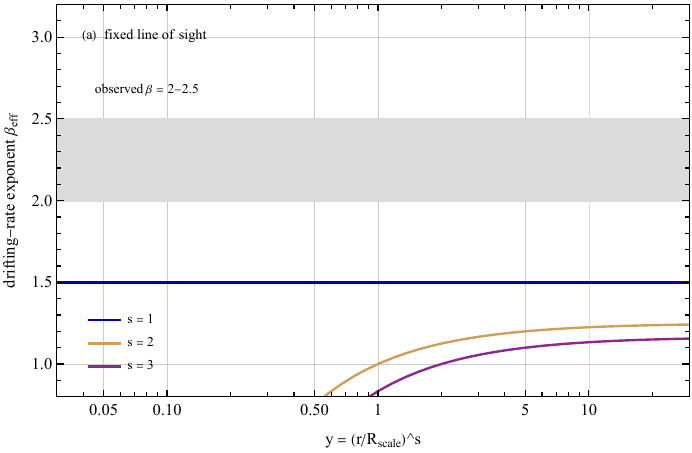}
\epsscale{0.9}
\plotone{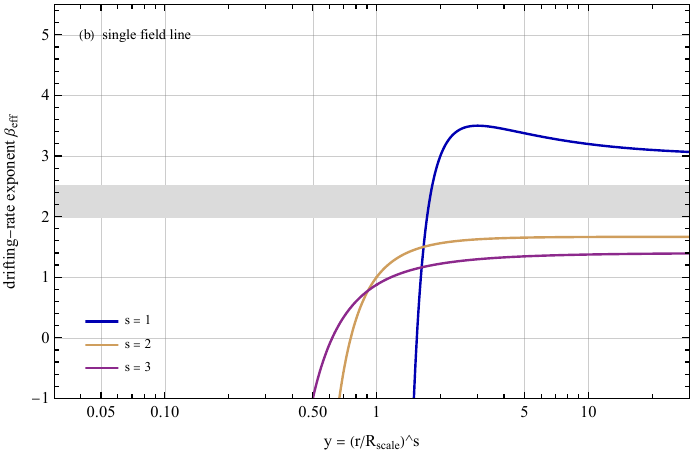}
\caption{Drifting-rate exponent $\beta_{\rm eff}=d\ln|\dot\nu|/d\ln\nu$ versus $y=(r/R_{\rm scale})^{s}$ for the profile of equation~(\ref{eq:gammaS}). (a) Fixed line of sight, equation~(\ref{eq:betA}), for $s=1,2,3$, with limits $3/2$, $5/4$, and $7/6$. (b) Single field line, equation~(\ref{eq:betB}), with limits $3$, $5/3$, and $7/5$; only $s=1$ enters the observed range, and only for $1.73\lesssim y\lesssim1.83$. The grey band marks the observed range $\beta\simeq2$--$2.5$.}
\label{fig:betagen}
\end{figure}

For ICS the limits of equations~(\ref{eq:betA}) and~(\ref{eq:betB}), plotted in Figure~\ref{fig:betagen}, both decrease with $s$: for $s=1,2,3$ they are $3/2$, $5/4$, $7/6$ and $3$, $5/3$, $7/5$. The fixed-sight limit exceeds 2 only for $s\le1/2$, which is hard to motivate for a cooling bunch. The field-line limit reaches 2 at $s=3/2$ and $2.5$ at $s=7/6$, so $7/6\lesssim s\lesssim3/2$ reproduces the observed band.

With a decaying seed the limits are those of equation~(\ref{eq:betaseedlim}). At $s=0$ the data require $2/3\lesssim p\lesssim1$ at a fixed line of sight and $7/3\lesssim p\lesssim3$ along a field line. The exponent depends only on $2s+p$ (or $2s-1+p$), so profiles sharing this combination are indistinguishable within the errors: a measured $\beta$ alone determines neither index.

\subsection{Curvature radiation versus ICS}

The two frameworks drift for different reasons. In curvature radiation the frequency is set by field geometry (equations~\ref{eq:nuC}--\ref{eq:rfmnu}); with $\gamma$ fixed, $\beta$ is a pure number fixed by geometry, independent of $\gamma$, field strength, and radius, so a measured frequency reads off a radius. In ICS equation~(\ref{eq:icsfreq}) has no radius: at constant $\nu_0$ the mapping comes from the declining $\gamma$, and $\beta$ measures the shape of $\gamma(r)$ on the energy-loss scale. Table~\ref{tab:compare} summarizes the predictions.

The distinction weakens once the seed decays: equation~(\ref{eq:alphaseed}) shows that $pw/(1+w)$ enters the slope like $2sy/(1+y)$, so at large radius only $2s+p$ (or $2s-1+p$) is measurable, and constant $\gamma$ with $p=1$ or 3 reproduces $\beta=2$ without cooling. The exponent diagnoses the decline of $\gamma^2\nu_0$; separating cooling from damping needs the break position, which depends on $t_{\rm scale}$ (Figure~\ref{fig:tstrack}).

Two signatures separate the frameworks. First, frequency dependence: curvature radiation gives nearly constant $\beta\simeq2$--$3$ over a wide band, while in ICS $\beta$ steepens toward low frequencies as it rises to its asymptote (Figure~\ref{fig:betagen}); this constrains $s$ and $R_{\rm scale}$ separately. Second, drift direction: the brief upward segment built into ICS below the turnover makes a sample mostly downward drifting, and its rarity favors $s\gtrsim1$; curvature radiation needs aberration or twisted fields (Paper I) or propagation \citep{tuntsov21,liphysics26} to drift upward.

\begin{table*}
\centering
\small
\caption{Predictions for FRB frequency drifting in the two frameworks.}
\label{tab:compare}
\begin{tabular}{@{}M{0.28\textwidth}M{0.34\textwidth}M{0.30\textwidth}@{}}
\hline\hline
Model and geometry & Prediction & Observational comparison \\
\hline
Curvature radiation, fixed line of sight & $\nu_c\propto r^{-1}$, $\dot\nu\propto\nu^2$; monotonic down drift & Close to the measured range \\
Curvature radiation, along a field line & $\nu_c\propto r^{-1/2}$, $\dot\nu\propto\nu^3$; monotonic down drift & Steeper than the measured $\beta\simeq2$--$2.5$, but not excluded \\
\hline
ICS, fixed line of sight & $\nu\propto[1+(r/R_{\rm scale})^{s}]^{-2}$; monotonic down drift & $\beta_{\rm eff}\to(2s+1)/2s$, which exceeds 2 only for $s\le1/2$ \\
ICS, along a field line & $\nu\propto r[1+(r/R_{\rm scale})^{s}]^{-2}$; brief up drift, then down drift & $\beta_{\rm eff}\to(2s+1)/(2s-1)$, in the observed range for $7/6\lesssim s\lesssim3/2$ \\
\hline
Decaying seed, either geometry & $\nu\propto[1+(t/t_{\rm scale})^p]^{-1}$ times either ICS row & $\beta_{\rm eff}\to1+1/(2s+p)$ or $1+2/(2s-1+p)$; for $s=0$, $\beta=2$ at $p=1$ (fixed line of sight) or $p=3$ (along a field line), degenerate with curvature radiation \\
\hline\hline
\end{tabular}
\end{table*}

\subsection{Previous work and caveats}

Both mechanisms have been discussed before, but not compared through $\beta$. Geometrical RFM for curvature radiation goes back to \citet{wang19,lyutikov20} and Paper I; here the two geometries are distinguished and the self-consistent exponent derived (Appendix~\ref{app:selfcons}). For ICS, \citet{zhang22} attributed the drift to a declining $\gamma$ or a damping seed, and \citet{quzhang24} developed the microphysics; the present work derives $\beta$ in closed form for both geometries and general $\gamma(r)$ and $\nu_0(t)$, and shows that the two causes are degenerate in $\beta$.

Other explanations act on different scales and are not constrained by $\beta$. Plasma lensing gives drifts of either sign with polarization-angle jumps \citep{tuntsov21,liphysics26}; synchrotron-maser shocks give $\nu_{\rm pk}\propto t^{-3/(8-2k)}$ at radii $\sim10^{12}$--$10^{13}$~cm \citep{metzger19,margalit20,rajabi20}; a toy model gives $\beta=1+1/\beta_{\rm M}$ \citep{metzger22}; induced upscattering ties $\nu\sim\Gamma^2\nu_0$ to an accelerating outflow \citep{beloborodov26,nishiura26}. These are best separated by combining drift measurements with polarization and bandwidth.

Several simplifications remain: small-angle geometry (equations~\ref{eq:rho}, \ref{eq:thetai}), the two viewing configurations treated separately, constant $\nu_0$ in Sections~\ref{sec:icssight}--\ref{sec:icsfield}, and a phenomenological seed decay (Section~\ref{sec:seed}). A twisted field or sweeping line of sight can reverse the drift (Paper I; \citealt{qiu23}). The indices $s$ and $p$ are free, with no first-principles calculation of $\gamma(r)$ or seed damping.

\section{Conclusions}

Curvature radiation with constant $\gamma$ gives $\beta=2$ at a fixed line of sight and $3$ along a field line. For ICS with a declining $\gamma$ and constant seed, $\beta\to(2s+1)/(2s)$ and $(2s+1)/(2s-1)$, respectively; the observed 2--2.5 selects $7/6\lesssim s\lesssim3/2$ along a field line, with a brief upward drift before the downward branch. With a decaying seed, $\beta$ depends only on $2s+p$ (or $2s-1+p$), and $p=1$ or 3 with constant $\gamma$ reproduces $\beta=2$. A steepening drift favors ICS but cannot distinguish cooling from damping; the break position and absolute normalization are needed to determine $t_{\rm scale}$, $R_{\rm scale}$, and $\gamma_0$.

\appendix
\section{Two radius--observer-time relations}
\label{app:rt}

The two relations between emission radius and observer time used above are not independent. Both follow from the arrival-time equation~(\ref{eq:arrival}), but they retain different dominant terms under mutually exclusive viewing geometries.

For a fixed line of sight the bunch samples different field lines as it moves outward, with the emission colatitude fixed at $\theta_{\rm em}=2\theta_{\rm obs}/3$ and hence $\Delta=\theta_{\rm obs}/3$ frozen. Then $r\cos\Delta-r_0\cos\Delta_0=(r-r_0)\cos\Delta$; since the displacement is nearly radial, $t\simeq(r-r_0)/c$, and equation~(\ref{eq:arrival}) becomes
\begin{equation}
t_{\rm obs}\simeq t\left[1-\cos\left(\theta_{\rm obs}/3\right)\right]=\frac{t}{f},
\end{equation}
which together with equation~(\ref{eq:rt}) gives equation~(\ref{eq:rA}). The observer time is here the radial light-travel time reduced by the geometric factor $1/f$.

For motion along a single field line the colatitude grows and $\Delta$ is no longer frozen. Substituting $\cos\Delta\simeq1-r/(8r_e)$ into equation~(\ref{eq:arrival}) gives
\begin{equation}
t_{\rm obs}=t-\frac{r-r_0}{c}+\frac{r^2-r_0^2}{8r_ec}.
\end{equation}
At small colatitude the motion along the line is nearly radial, $dr/dt\simeq c$, so that $t-(r-r_0)/c\simeq0$ and the first two terms cancel, leaving
\begin{equation}
t_{\rm obs}\simeq\frac{r^2-r_0^2}{8r_ec},
\end{equation}
which is equation~(\ref{eq:rB}). The radial contribution cancels against the coordinate time itself; the observer time is instead dominated by the angular term.

The two relations are therefore limiting cases of the same exact equation under mutually exclusive geometries, and are not contradictory. They do, however, give different exponents: if $\nu\propto r^{-\alpha}$ and $r\propto t_{\rm obs}^{\,n}$, then
\begin{equation}
\beta=\frac{d\ln|\dot\nu|}{d\ln\nu}=1+\frac{1}{n\alpha}.
\end{equation}
Equation~(\ref{eq:rA}) has $n=1$ and equation~(\ref{eq:rB}) has $n=1/2$ at large radius, so the second term of $\beta$ differs by a factor of two; Appendix~\ref{app:selfcons} works out the fully self-consistent case.

\section{Self-consistent curvature radiation}
\label{app:selfcons}

\begin{figure}
\epsscale{0.85}
\plotone{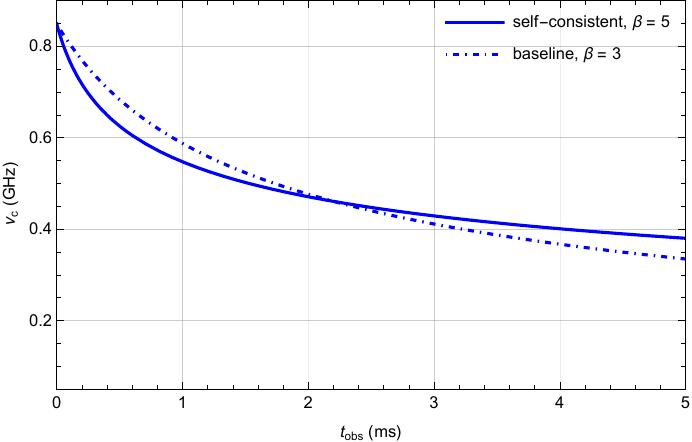}
\caption{Curvature radiation along a single field line with a constant Lorentz factor, comparing the baseline radius--observer-time relation of equation~(\ref{eq:nufield}) (dot-dashed, $\beta=3$) with the self-consistent one of equation~(\ref{eq:nuself}) (solid, $\beta=5$). Computed with $\gamma\simeq630$, $r_e=5\times10^{9}$~cm, $r_0=5\times10^{8}$~cm, and $\theta_{\rm obs}=1$~rad; both curves are normalized to $\nu_0\simeq0.85$~GHz.}
\label{fig:selfcons}
\end{figure}

Section~2 adopts equation~(\ref{eq:rA}) along a field line, reproducing the baseline drift of Paper I shown in Figure~\ref{fig:CR}. At a fixed line of sight the RFM and hence the drift are unchanged by the self-consistent relation, so $\beta=2$ as in Section~2. Along a single field line the baseline relation gives ($\alpha=1/2$, $n=1$)
\begin{equation}
\nu_c(t_{\rm obs})=\nu_{0,\rm field}\left(1+\frac{fct_{\rm obs}}{r_0}\right)^{-1/2},
\label{eq:nufield}
\end{equation}
with $\beta=3$; the self-consistent relation of equation~(\ref{eq:rB}) ($n=1/2$), which leaves the RFM unchanged, gives
\begin{equation}
\nu_c(t_{\rm obs})=\nu_{0,\rm field}\left(1+\frac{t_{\rm obs}}{\tau_B}\right)^{-1/4},
\qquad \tau_B\equiv\frac{r_0^2}{8r_ec},
\label{eq:nuself}
\end{equation}
with $\beta=5$, where $\nu_{0,\rm field}$ is the value of $\nu_0=3c\gamma^3/4\pi\rho_0$ for the field-line row of equation~(\ref{eq:rho}). With $n=1/2$ and $\alpha=1/2$ the exponent of Appendix~A is $\beta=5$, versus $\beta=3$ for the baseline $n=1$. For $\gamma\simeq630$, $r_e=5\times10^9$~cm, $r_0=5\times10^8$~cm, and $\theta_{\rm obs}=1$~rad, one has $\nu_0\simeq0.85$~GHz; the two curves are compared in Figure~\ref{fig:selfcons}.
Self-consistency thus steepens the field-line exponent from $3$ to $5$, farther from the measured $\beta\simeq2$--$2.5$; the fixed line of sight remains compatible with the data.

\begin{acknowledgments}
This work is supported by NSFC (12133004) and the National SKA Program of China (No. 2020SKA0120300). The AI agent WorkBuddy (Tencent, version 5.11.3) is employed in carrying out the detailed works.
\end{acknowledgments}

\bibliographystyle{aasjournalv7.1}
\bibliography{references}

\end{document}